\documentclass[11pt]{article}

\usepackage[margin=1in]{geometry}
\usepackage{amsmath,amssymb,bm}
\usepackage{graphicx}
\usepackage{booktabs}
\usepackage{siunitx}
\usepackage{xcolor}
\usepackage{hyperref}
\usepackage{enumitem}
\usepackage{microtype}

\hypersetup{
    colorlinks=true,
    linkcolor=blue,
    citecolor=blue,
    urlcolor=blue
}

\newcommand{\scsqd}{SC-SQD}

\newcommand{\ccsd}{CCSD}
\newcommand{\casscf}{CASSCF}
\newcommand{\casci}{CASCI}
\newcommand{\dmrg}{DMRG}

\title{\textbf{Self-Consistent Sample-Based Quantum Diagonalization for Orbital-Optimized Electronic Structure}}

\author{
Fatemeh Ghasemi\\[0.3em]
\small \textit{Quantum Business Frontier Division} (QBFD), \\ \small \textit{Yonsei University}, \\ \small International Campus, South Korea\\
}

\date{}

\begin{document}
\maketitle

\begin{abstract}
Sample-based quantum diagonalization (SQD) provides a quantum--classical framework for reconstructing correlated electronic states through quantum sampling and classical
subspace diagonalization. Leveraging the capabilities of SQD, we develop a self-consistent sample-based quantum diagonalization (\scsqd) framework that integrates quantum sampling, electronic-state reconstruction, and molecular
orbital optimization within an iterative procedure. At each macro-cycle, one- and two-particle reduced density matrices obtained from the reconstructed electronic states are employed to determine orbital rotations and update the active-space
Hamiltonian. The electronic state is subsequently reconstructed within the updated molecular orbital basis.
The method is investigated for N$_2$ at different internuclear distances using AS(10e,8o) on quantum hardware. Benchmarking against \casci\ and \dmrg\
reveals sub-millihartree energy deviations within the corresponding orbital bases.  Energy reductions are achieved without systematic expansion of the reconstructed determinant subspace. Increasing the number
of samples per batch further improves the agreement with classical reference energies. Analysis of natural orbital occupation numbers and molecular orbital overlaps reveals geometry-dependent changes in the electronic structure associated with self-consistent orbital optimization. These results reflect the potential of SQD as a foundation for developing advanced quantum--classical algorithms for obtaining orbital-optimized correlated electronic
states on current quantum hardware.

\end{abstract}

\section{Introduction}

\begin{figure}
    \centering
    \includegraphics[width=1\linewidth]{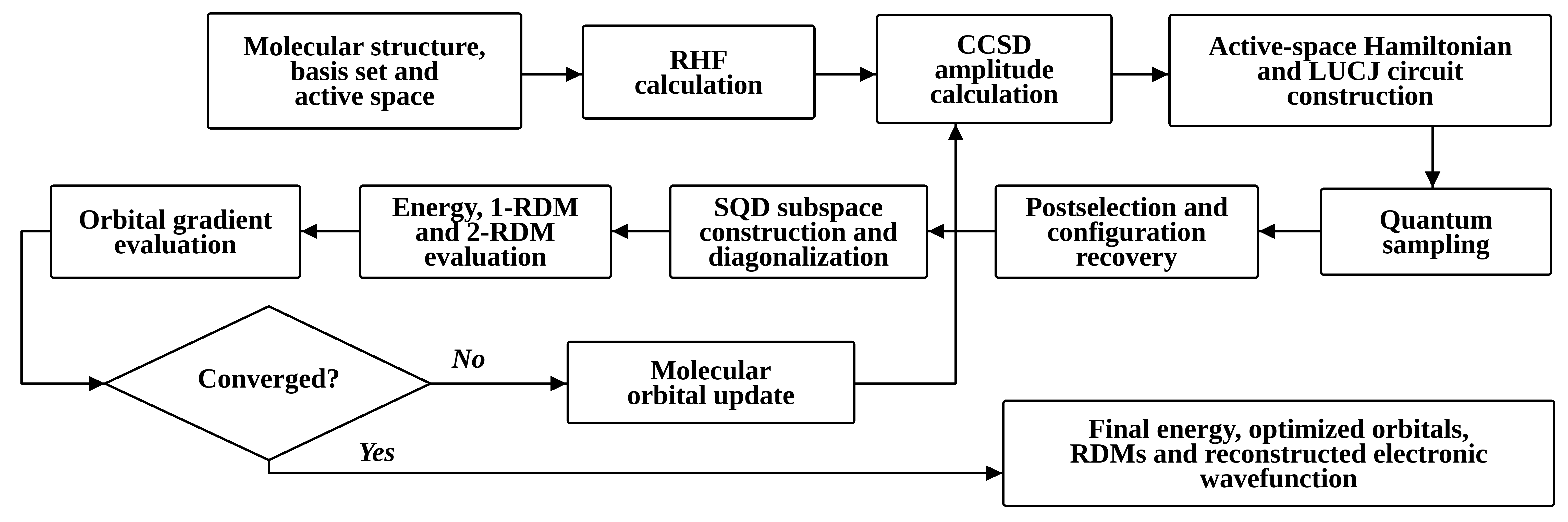}
    \caption{Schematic representation of the SC-SQD workflow. Quantum sampling and subspace diagonalization are combined with iterative molecular orbital optimization. The active-space Hamiltonian and LUCJ circuit are updated at each macro-cycle, yielding the final ground-state energy, optimized molecular orbitals, reduced density matrices, and reconstructed electronic wavefunction.}
    \label{Fig 1}
\end{figure}

Accurate electronic-structure calculations require a compact representation of electron correlation in a Hilbert space whose dimension grows combinatorially with the number of active orbitals and electrons. Exact diagonalization within a complete active space therefore becomes rapidly intractable as the active space grows, motivating both approximate classical methods and hybrid quantum--classical approaches \cite{Bogu, Schol, Holm}.
\\
Near-term quantum algorithms for chemistry face a complementary difficulty. Although quantum processors can directly represent many-electron wavefunctions, deep variational circuits and repeated expectation-value estimation remain costly on noisy hardware. The Quantum selected configuration interaction (QSCI) method provides a different strategy: the quantum processor is used primarily to prepare and sample a physically motivated state, while the resulting configurations define reduced subspaces in which the molecular Hamiltonian is diagonalized classically \cite{Kan}. Sample-based quantum diagonalization (SQD) extends the original QSCI method by incorporating configuration recovery to restore the target electron numbers in noisy quantum samples. Through iterative configuration recovery, subspace construction, and classical Hamiltonian diagonalization, SQD mitigates the effects of sampling noise and captures correlated ground-state information without requiring a variational optimization loop on the quantum processor \cite{Roble, Motta, Eshgh}.
\\
The accuracy of sample-based electronic-structure methods depends not only on the quantum state-preparation circuit but also on the quality and size of the reconstructed determinant subspace, which are influenced by the choice of the one-particle orbital basis \cite{Sugi}. An inadequate orbital representation may limit the recovery of electron correlation within a finite determinant subspace \cite{Yao}, motivating the incorporation of orbital optimization into sample-based approaches. 
\\
In multireference quantum chemistry, orbital optimization is central to methods such as the complete active-space self-consistent field (\casscf) method, in which the configuration interaction coefficients and molecular orbitals are optimized self-consistently \cite{Roos}. A fixed orbital basis may therefore be suboptimal for SQD, as the efficiency of the wavefunction representation depends on the choice of molecular orbitals. Consequently, important electronic configurations may remain inadequately represented
within the sampled determinant subspace, even when the projected Hamiltonian is accurately diagonalized \cite{Sugi, Yao}.
\\
This motivates a self-consistent formulation \cite{Roothaan1951,Werner1980} in which the sampled correlated state is used to improve the orbital basis, and the improved orbital basis in turn defines the next quantum sampling problem. In this work, we develop such a self-consistent SQD (\scsqd) workflow. The method combines correlated quantum sampling initialized from coupled-cluster singles and doubles (\ccsd) amplitudes \cite{Purvis1982}, SQD-based subspace reconstruction and diagonalization, one- and two-particle reduced density matrices (RDMs) \cite{Coleman1963} extracted from the reconstructed state, and orbital rotations driven by the corresponding multi configurational orbital gradient.
The central feedback loop is summarized in Fig. \ref{Fig 1}.
Unlike conventional SQD, which employs a fixed orbital basis, SC-SQD allows the sampled determinant subspace to evolve with the molecular orbital basis through repeated quantum sampling and subspace reconstruction.
\\
In this study, we formulate and implement a self-consistent orbital-optimization framework while preserving the sampled-subspace structure of SQD. Using the N$_2$ molecule at different internuclear distances with an active space
of 10 electrons in eight spatial orbitals, AS(10e,8o), we investigate the influence of the orbital-optimization step size on energy convergence and orbital-gradient reduction. We examine the evolution of the reconstructed determinant subspace and the diversity of quantum samples throughout the self-consistent procedure. The accuracy of SC-SQD is assessed against CASCI \cite{Olsen} and DMRG \cite{White1992, White1999, Chan2011} reference calculations, with particular attention to the influence of the number of samples per batch. Finally, changes in natural orbital occupation numbers and molecular orbital
overlaps are analyzed to characterize the electronic structure resulting from self-consistent orbital optimization.

\section{Theory and Method}
\subsection{Self-consistent SQD with orbital optimization}

The present approach combines sample-based quantum diagonalization (SQD) with self-consistent orbital optimization. SQD is employed as the correlated active-space solver, while the orbital-update procedure provides a feedback mechanism through which the molecular-orbital basis is adapted to the reconstructed correlated state. Since both SQD and multiconfigurational orbital optimization are established methodologies, the discussion below focuses primarily on their coupling within the present workflow.
\\
Starting from a restricted Hartree--Fock calculation \cite{Roothaan1951,Hartree1928,Fock1930}, an active orbital space is defined and a coupled-cluster singles and doubles (CCSD) calculation is performed in the current molecular-orbital basis. The resulting nonzero single- and double-excitation amplitudes, $t_1$ and $t_2$, are used to parameterize the correlated LUCJ/UCJ-type state \cite{Motta} employed for quantum sampling. Measurement of this state on the quantum processor generates a distribution of occupation-number bitstrings that provides the configuration pool for the subsequent SQD calculation.
\\
Within SQD, the sampled configurations are restricted to the target particle-number sector and supplemented through configuration recovery following the established SQD procedure. The molecular Hamiltonian is then diagonalized within the resulting selected determinant subspace, yielding an approximate correlated ground state,

\begin{equation}
|\Psi_{\mathrm{SQD}}\rangle
=
\sum_I c_I |D_I\rangle ,
\end{equation}
\\
where $|D_I\rangle$ denotes a Slater determinant contained in the reconstructed subspace and $c_I$ is the corresponding configuration-interaction coefficient. The detailed sampling, configuration-recovery, and selected-subspace diagonalization procedures follow the standard SQD formulation and are not modified in the present work.
\\
The reconstructed SQD state is subsequently used to evaluate the one- and two-particle reduced density matrices \cite{Coleman1963,Mazziotti2012},

\begin{equation}
\gamma_{pq}
=
\langle\Psi_{\mathrm{SQD}}|
a_p^\dagger a_q
|\Psi_{\mathrm{SQD}}\rangle ,
\end{equation}
\\
and

\begin{equation}
\Gamma_{pqrs}
=
\langle\Psi_{\mathrm{SQD}}|
a_p^\dagger a_q^\dagger
a_s a_r
|\Psi_{\mathrm{SQD}}\rangle .
\end{equation}
\\
These reduced density matrices provide the correlated one- and two-electron information required for the orbital optimization. They are supplied to the multiconfigurational orbital-gradient evaluation, which determines the response of the electronic energy to rotations between the molecular orbitals. The orbital coefficients at macro-cycle $k$ are updated according to

\begin{equation}
\mathbf{C}^{(k+1)}
=
\mathbf{C}^{(k)}
e^{\boldsymbol{\kappa}^{(k)}} ,
\end{equation}
\\
where $\boldsymbol{\kappa}^{(k)}$ is the anti-Hermitian orbital-rotation matrix to preserve the orthonormality of the molecular orbitals during orbital optimization. 
In the present implementation, the orbital rotation is generated from the orbital gradient $g^{(k)}$ according to
\begin{equation}
\Delta\boldsymbol{\kappa}^{(k)}
=-\alpha^{(k)}(\eta)\mathbf{P}^{(k)}
\mathbf{g}^{(k)},
\end{equation}
where $\mathbf{P}^{(k)}$ denotes the diagonal Hessian preconditioner and $\alpha^{(k)}(\eta)$ is a scaling
factor determined by the selected orbital-optimization step size $\eta$, which constrains the maximum absolute orbital-rotation parameter.
\\
Following the orbital rotation, the one- and two-electron integrals are transformed to the updated molecular-orbital basis and the active-space Hamiltonian is reconstructed. Because the coupled-cluster amplitudes depend on the underlying orbital representation, the CCSD calculation is repeated in the updated basis rather than retaining the amplitudes obtained in the preceding macro-cycle. This generates a new set of amplitudes,

\begin{equation}
\left\{
t_1^{(k+1)},
t_2^{(k+1)}
\right\},
\end{equation}
\\
which is subsequently used to construct the correlated sampling state for the next quantum calculation. Consequently, both the active-space Hamiltonian and the quantum sampling distribution evolve together with the molecular-orbital basis during the self-consistent procedure.
\\
The overall SC-SQD macro-cycle can therefore be represented as

\begin{equation}
\mathbf{C}^{(k)}
\rightarrow
\hat{H}^{(k)}
\rightarrow
\left\{
t_1^{(k)},t_2^{(k)}
\right\}
\rightarrow
|\Psi_{\mathrm{sample}}^{(k)}\rangle
\rightarrow
|\Psi_{\mathrm{SQD}}^{(k)}\rangle
\rightarrow
\left\{
\gamma^{(k)},\Gamma^{(k)}
\right\}
\rightarrow
\mathbf{g}^{(k)}
\rightarrow
\mathbf{C}^{(k+1)} .
\end{equation}
\\
The updated orbital basis defines a new Hamiltonian and correlated sampling state, after which quantum sampling and SQD reconstruction are repeated. The macro-cycle is continued until the adopted energy and orbital-gradient convergence criteria are satisfied. In contrast to orbital optimization performed within a fixed selected determinant space, the present procedure refreshes the correlated quantum sampling after each orbital update, allowing the determinant distribution entering SQD to adapt together with the molecular-orbital basis.
\\
The convergence of the self-consistent procedure is monitored using both the change in the total energy and the norm of the orbital gradient. In the macro-cycle $k$, the energy change is defined as

\begin{equation}
\Delta E^{(k)}
=
E_{\mathrm{tot}}^{(k)}
-
E_{\mathrm{tot}}^{(k-1)},
\end{equation}
\\
while the orbital convergence is characterized by

\begin{equation}
g^{(k)}
=
\sqrt{
\sum_i
\left|g_i^{(k)}\right|^2
}
\end{equation}
\\
where the individual orbital-gradient components are
defined as \cite{Roos,Werner1985}

\begin{equation}
g_i^{(k)} =
\left.
\frac{\partial E^{(k)}(\boldsymbol{\kappa})}
{\partial \kappa_i}
\right|_{\boldsymbol{\kappa}=\mathbf{0}},
\end{equation}
\\
where $\kappa_i$ denotes the $i$th independent
orbital-rotation parameter and
$E^{(k)}(\boldsymbol{\kappa})$ represents the electronic
energy evaluated with the reconstructed SQD state
under orbital rotations at macro-cycle $k$.
The SC-SQD calculation is considered converged when both $
\left|
\Delta E^{(k)}
\right|
<
\varepsilon_E$
and
$
g^{(k)}
<
\varepsilon_g
$
are satisfied, where $\varepsilon_E$ and $\varepsilon_g$ denote the adopted energy and orbital-gradient thresholds, respectively. 
\\
The orbital-optimization procedure adopted in this work follows the established multiconfigurational orbital-rotation
framework \cite{Roos,Werner1985}. The distinctive feature of SC-SQD lies in coupling this procedure self-consistently
with quantum sampling and SQD-based electronic-state reconstruction. In our implementation, the RDMs reconstructed from the SQD wavefunction are supplied to the PySCF multiconfigurational orbital-response routines to obtain the orbital gradient and generate the corresponding unitary rotation of the molecular-orbital coefficients. 
The feedback between the reconstructed SQD state, orbital basis, state-preparation amplitudes, and subsequent quantum sampling constitutes the central feature of the SC-SQD workflow considered here.

\subsection{Computational Details}

Electronic structure calculations were performed for the N$_2$ molecule at internuclear distances of 0.9, 1.1, 1.5, and 2.1 \AA{} using the 6-31G basis set \cite{Hehre1972}. The initial molecular orbitals were obtained from restricted Hartree–Fock (RHF) calculations using PySCF program package \cite{Sun2020}. An active space comprising 10 electrons in eight spatial orbitals, AS(10e,8o), was considered, with two doubly occupied core orbitals treated as inactive. The active-space Hamiltonian was represented using 16 logical qubits through the Jordan–Wigner transformation \cite{Jordan1928, Seeley2012}.
\\
The quantum sampling circuits were constructed using a single-repetition local unitary cluster Jastrow (LUCJ) ansatz initialized with restricted coupled-cluster singles and doubles amplitudes. The CCSD \cite{Purvis1982} amplitudes were recalculated in the updated molecular orbital basis at each SC-SQD macro-cycle. Quantum circuits were implemented using Qiskit \cite{JavadiAbhari2024} and ffsim, transpiled with optimization level 3, and executed on \texttt{ibm\_aachen}, the IBM quantum processor Heron r3 type, using the SamplerV2 primitive. Each SC-SQD macro-cycle employed 50,000 quantum measurement shots. The number of samples per batch was set to 250, 300, 500, or 600, depending on the computational setting, and remained fixed throughout the corresponding self-consistent optimization.
\\
The SQD calculations were performed using the Qiskit SQD add-on, with five configuration-recovery and subspace-diagonalization iterations and five batches per iteration. The number of samples per batch was varied to investigate its influence on the accuracy of the reconstructed electronic states. The Davidson eigensolver was employed with a maximum of 200 iterations. The reported SC-SQD energies were obtained by averaging the energies of the five batches from the final SQD iteration, including the inactive-core and nuclear repulsion contributions.
The orbital optimization was performed using the first- and second-order reduced density matrices averaged over the five reconstructed electronic states. Orbital gradients and diagonal Hessian elements were evaluated using PySCF. A diagonal-Hessian-preconditioned orbital update was employed, with the maximum orbital rotation controlled by the selected step size. A maximum of 25 SC-SQD macro-cycles was allowed, with energy and orbital-gradient convergence thresholds of $10^{-6}$ Ha and $10^{-5}$ Ha, respectively. The energy and orbital-gradient convergence thresholds
are defined to enable automatic termination of the self-consistent procedure when both criteria are satisfied. In the present study, however, the number of macro-cycles was limited to 25 to investigate the performance of SC-SQD within a fixed computational budget, irrespective of whether the strict convergence
criteria were reached.
The energy and orbital-gradient thresholds serve exclusively as stopping criteria and do not enter the electronic-state reconstruction or orbital-update
equations. Therefore, the convergence behavior can be assessed using alternative tolerances based on the numerical results obtained within 25 macro-cycles.
\\
Classical reference calculations were performed using complete active space configuration interaction (CASCI) and the density matrix renormalization group (DMRG) method. CASCI calculations were performed using PySCF, while DMRG calculations employed the Block2 solver with a maximum bond dimension of 500 and a convergence tolerance of $10^{-10}$ Ha. Both reference methods employed the same active space and molecular orbitals as SC-SQD at each macro-cycle, without independent orbital optimization, ensuring a consistent comparison of the reconstructed electronic states.

\section{Results}
We evaluate the performance of SC-SQD by examining the effect of iterative orbital optimization on the ground-state energy and the size of the reconstructed determinant subspace. We first consider the nitrogen molecule (N$_2$) at four internuclear distances of 0.9, 1.1, 1.5, and 2.1 \AA, providing a benchmark that covers different electronic correlation regimes, from compressed and near-equilibrium geometries to strongly stretched configurations.
\\
The numerical analysis focuses on the convergence behavior of the self-consistent procedure, its sensitivity to the orbital-optimization step size, and the influence of the selected-subspace dimension on the accuracy of the reconstructed ground state. To assess the contribution of orbital adaptation beyond conventional SQD, the results are compared with fixed-orbital SQD and classical reference calculations. Particular attention is devoted to distinguishing the energetic contribution of orbital relaxation from the reduction of the selected-subspace truncation error.

\subsection{Influence of the orbital-optimization step size on SC-SQD convergence}
\begin{figure}
    \centering
    \includegraphics[width=0.95\linewidth]{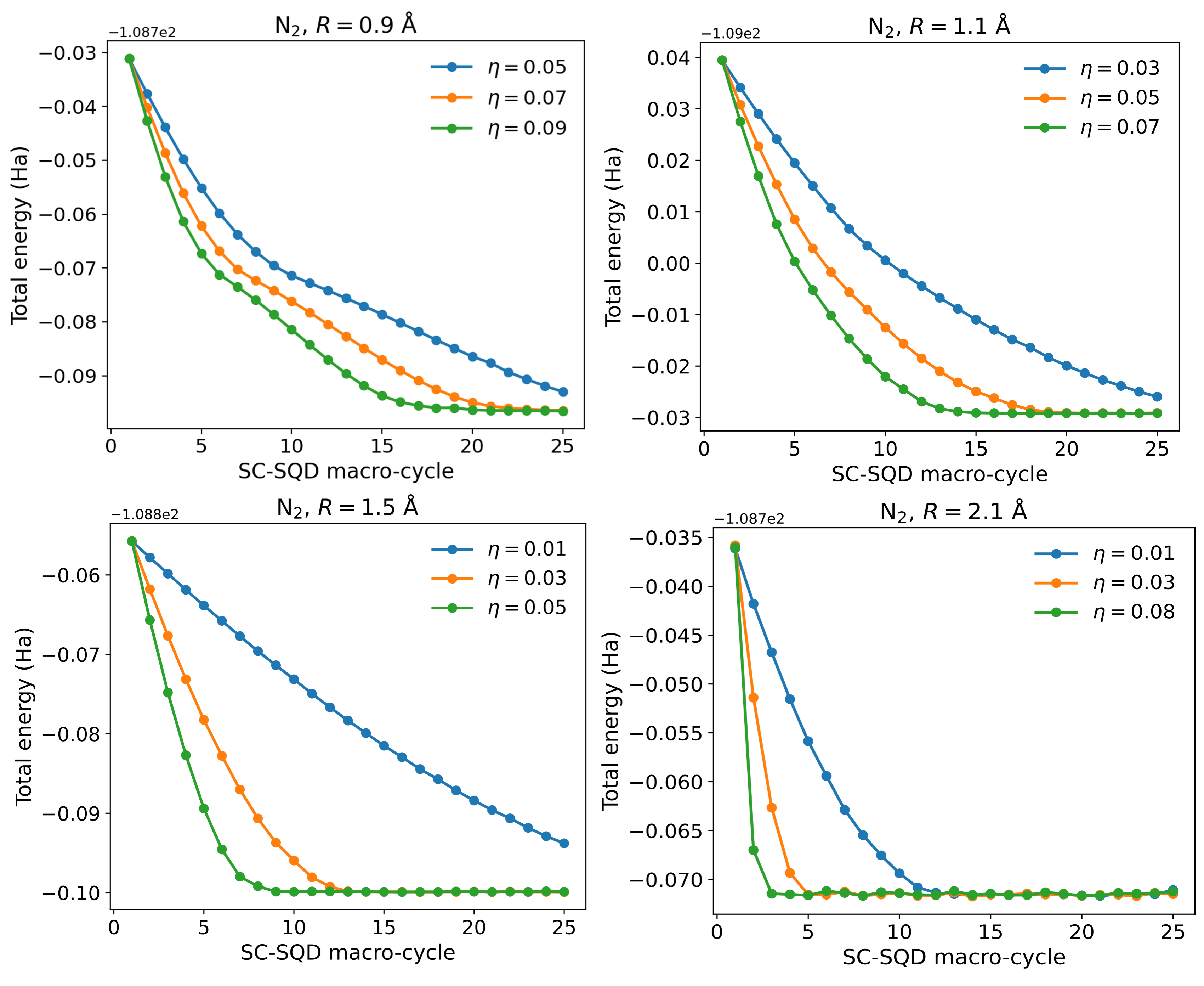}
    \caption{Influence of the orbital-optimization step size on the energy convergence of SC-SQD. Evolution of the mean total energy as a function of the self-consistent macro-cycle for N$_2$ at internuclear distances of (a) 0.9 \AA, (b) 1.1 \AA, (c) 1.5 \AA, and (d) 2.1 \AA. Different curves correspond to different orbital-optimization step sizes, ($\eta$). Each data point represents the mean total energy obtained from the SQD batches at the corresponding macro-cycle.}
    \label{Fig 2}
\end{figure}

Figure \ref{Fig 2} presents the evolution of the SC-SQD total energy for N$_2$ at four internuclear distances of 0.9, 1.1, 1.5, and 2.1 \AA, considering different orbital-optimization step sizes ($\eta$). At all investigated geometries, the self-consistent procedure lowers the mean total energy relative to the initial fixed-orbital SQD solution, yielding energy reductions of approximately 65, 69, 44, and 35 mHa, respectively, for the calculations reaching an energy plateau.
\\
Within the investigated parameter ranges, larger orbital-optimization step sizes generally accelerate energy stabilization, while calculations approaching an energy plateau exhibit similar total energies. For instance, at $1.5$ \AA, the calculation with ($\eta=0.05$) reaches an energy plateau within approximately nine macro-cycles, whereas that with ($\eta=0.01$) continues to exhibit energy relaxation after 25 macro-cycles. Furthermore, different orbital-optimization step sizes lead to similar energy values after a sufficient number
of macro-cycles, suggesting that the step size primarily influences the rate of energy reduction rather than the final calculated energy \cite{Yao}.
\\
From a computational perspective, each macro-cycle involves the reconstruction of the active-space Hamiltonian, correlated quantum sampling, selected-subspace diagonalization, and evaluation of the orbital gradient. An appropriate choice of the orbital-optimization step size may therefore reduce the number of quantum-classical feedback cycles required to reach the specified energy tolerance.

\subsection{Self-consistent convergence and sampled-subspace characteristics}

Five representative calculations with different internuclear 
distances, orbital-optimization step sizes ($\eta$), and 
sampling parameters are considered to examine the convergence characteristics of the SC-SQD procedure under different computational conditions. The parameters corresponding to each run are summarized in Table~\ref{table 1}.
\\
\begin{figure}
    \centering
    \includegraphics[width=0.95\linewidth]{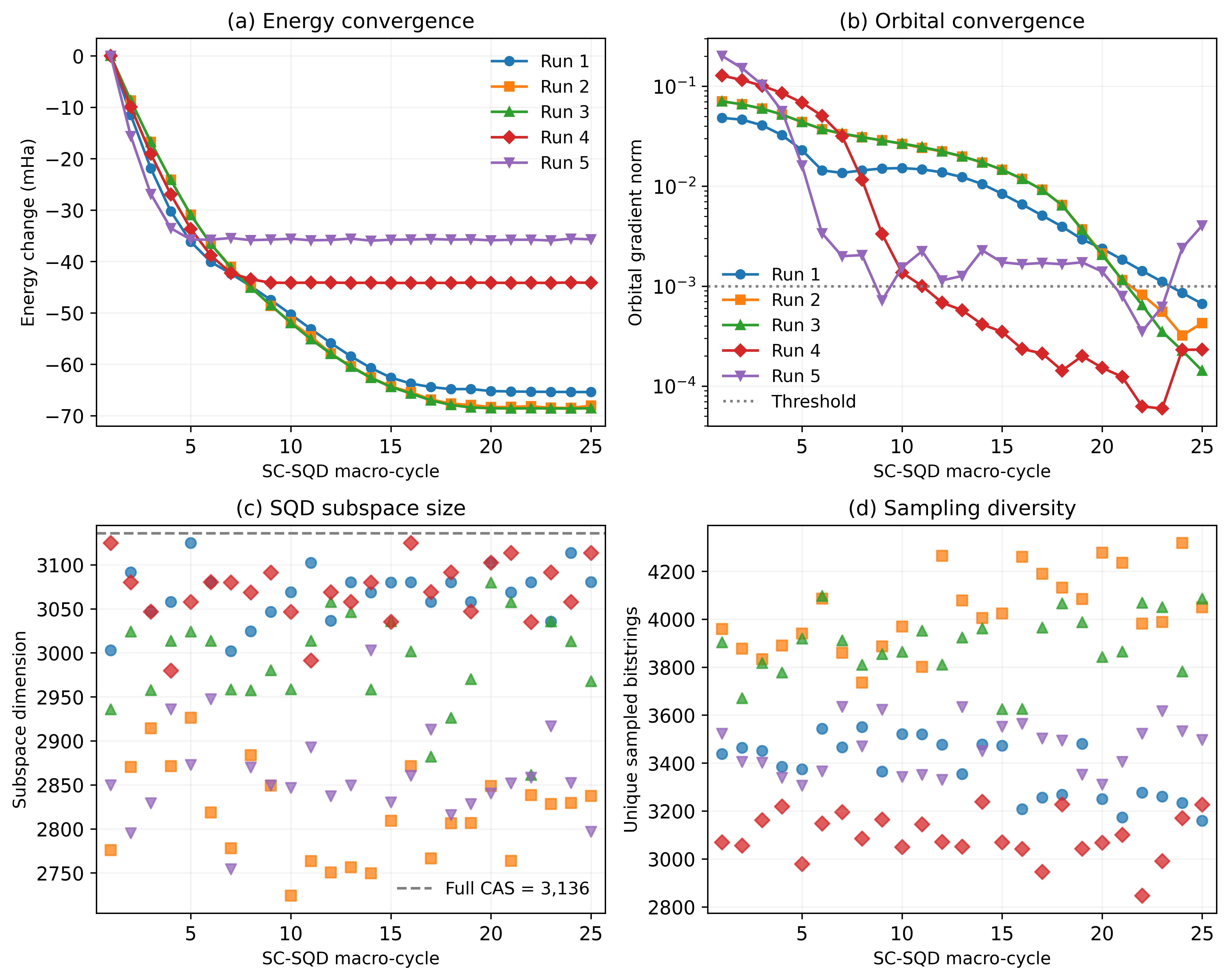}
    \caption{Self-consistent convergence and sampled-subspace 
characteristics of SC-SQD for five representative 
calculations with computational parameters specified in 
Table~\ref{table 1}. Evolution of (a) the total energy 
relative to the initial SQD energy, (b) the orbital-gradient 
norm, (c) the mean selected-subspace dimension, and (d) the 
number of unique sampled bitstrings over 25 macro-cycles. 
The horizontal dotted line in panel (b) indicates a reference orbital-gradient norm of $10^{-3}$~Ha used to assess approximate orbital stationarity within the considered 25 macro-cycles., while the horizontal 
dashed line in panel (c) represents the full CAS dimension 
of 3,136 determinants. Colors and marker shapes consistently 
identify the five calculations across all panels.}
    \label{Fig 3}
\end{figure}
\\
\begin{table}[htbp]
\centering
\caption{Computational parameters of the five representative 
SC-SQD calculations presented in Fig.~\ref{Fig 3}. 
The number of QPU shots is fixed at $5\times10^{4}$ 
for all calculations.}
\label{table 1}
\begin{tabular}{cccc}
\hline
Run & $R$ (\AA) & $\eta$ & Samples per batch \\
\hline
1 & 0.90 & 0.09 & 300 \\
2 & 1.10 & 0.05 & 250 \\
3 & 1.10 & 0.05 & 300 \\
4 & 1.50 & 0.05 & 300 \\
5 & 2.10 & 0.03 & 300 \\
\hline
\end{tabular}
\end{table}
\\
As shown in Fig.~\ref{Fig 3}(a), successive self-consistent updates yield energy reductions ranging from approximately 35 to 69~mHa. While the energy decreases rapidly during the initial macro-cycles, the magnitude of the energy change between successive iterations gradually diminishes as the orbital representation is optimized. The corresponding evolution of the orbital-gradient norm in Fig.~\ref{Fig 3}(b) provides a more direct measure of orbital stationarity. Within the considered limit of 25 macro-cycles, an orbital-gradient norm of $10^{-3}$ Ha was adopted
as a practical tolerance for assessing approximate orbital stationarity in the regime where electronic energy approaches stabilization. For Runs~1--4, the gradient norm decreases by approximately 
two to three orders of magnitude and falls below the threshold of $10^{-3}$ at the final macro-cycle. 
In contrast, Run~5 exhibits persistent fluctuations in the orbital-gradient norm despite the stabilization of the electronic energy after only a few macro-cycles.
This behavior may reflect the increased sensitivity of the orbital gradient to the reconstructed electronic state at larger internuclear distances, making the
adopted orbital-gradient tolerance more difficult to satisfy within the considered number of macro-cycles. These results motivate further investigation of the
relationship between the orbital-optimization step size, convergence thresholds, and the accuracy of the
reconstructed electronic state.
\\
Figures~\ref{Fig 3}(c) and \ref{Fig 3}(d) provide further insight into the evolution of the reconstructed determinant 
subspace. Despite the substantial reduction in the electronic energy, neither the reconstructed determinant subspace
dimension nor the number of unique sampled bitstrings exhibits a systematic increase over successive macro-cycles. Despite the substantial energy reduction observed in all five calculations, neither the
selected-subspace dimension nor the number of unique sampled bitstrings exhibits a systematic increase. This observation suggests that the energy improvement is not primarily associated with an expansion of the determinant subspace but with the
iterative optimization of the molecular orbital basis.
\\
The absence of systematic subspace growth during energy 
minimization is an important characteristic of the SC-SQD 
framework. Rather than progressively increasing the number 
of determinants to improve the ground-state description, 
SC-SQD modifies the orbital basis in which these determinants 
are represented. The resulting orbital rotations modify the 
electronic Hamiltonian and can redistribute the contributions 
of individual determinants to the correlated wavefunction. 
Therefore, successive macro-cycles can produce energetically 
improved solutions within subspaces of comparable dimensions. 
Although the present calculations employ relatively large fractions of the complete active space, these results establish 
that self-consistent energy improvement does not require a progressive expansion of the diagonalization subspace. The influence of the number of samples per batch
on the accuracy of SC-SQD is examined in the
following section.

\subsection{Benchmarking SC-SQD against classical reference methods}
\begin{figure}
    \centering
        \makebox[\textwidth][c]{%
        \hspace*{-0.3cm}%
        \includegraphics[width=0.8\textwidth]{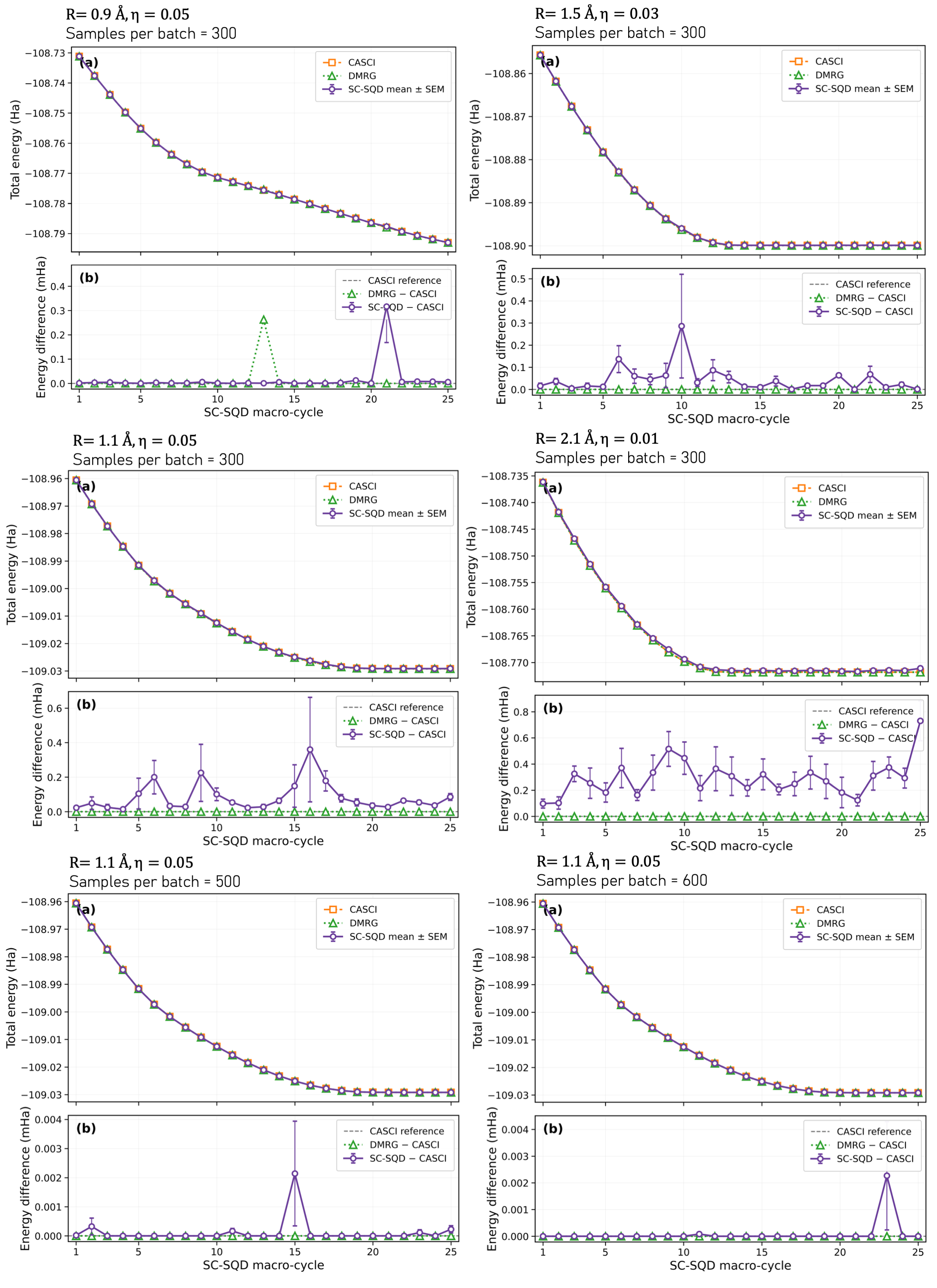}%
        \hspace*{0.01cm}%
        }
\caption{Benchmarking SC-SQD against classical electronic structure methods.
Comparison of SC-SQD, CASCI, and DMRG ground-state energies for N$_2$ using AS(10e,8o) over 25 self-consistent macro-cycles. For each computational setting, (a) shows the evolution of the total ground-state energies, and (b) presents the corresponding energy deviations from the CASCI reference. The upper and middle rows correspond to internuclear distances of 0.9, 1.5, 1.1, and 2.1~\AA{}, with orbital-optimization step sizes of 0.05, 0.03, 0.05, and 0.01, respectively, using 300 samples per batch. The bottom row illustrates the effect of increasing the number of samples per batch to 500 and 600 at an internuclear distance of 1.1~\AA{} with a fixed step size of 0.05.
SC-SQD energies are reported as the mean across SQD batches, with error bars representing the standard error of the mean. 
}
    \label{Fig 4}
\end{figure}

To assess the accuracy of the electronic ground-state reconstruction throughout the self-consistent procedure, the SC-SQD energies are compared with those obtained using complete active space configuration interaction (CASCI) and the density matrix renormalization group (DMRG). Both classical reference calculations are performed using the corresponding orbital representation at each macro-cycle, allowing the accuracy of SC-SQD to be evaluated independently of the energy 
improvement associated with orbital optimization.
\\
As shown in Fig.~\ref{Fig 4}, SC-SQD closely reproduces the 
energy evolution obtained from CASCI and DMRG across the investigated internuclear distances. The agreement is maintained 
throughout the self-consistent procedure, including the initial macro-cycles, where the orbital representation undergoes 
substantial changes. This observation indicates that the sampled determinant subspace remains sufficiently representative of the correlated electronic ground state as the orbital basis 
evolves. The close agreement between CASCI and DMRG further supports the reliability of the classical reference energies.
\\
A more quantitative assessment is provided by the energy 
differences relative to CASCI. For calculations performed 
with 300 samples per batch, the magnitude and fluctuations 
of the SC-SQD deviation depend on the molecular geometry. 
At an internuclear distance of 0.9~\AA{}, both SC-SQD and DMRG closely reproduce the CASCI reference energies throughout the self-consistent procedure. Isolated deviations of 0.263 and 0.316 mHa are observed for DMRG and SC-SQD at
macro-cycles 13 and 21, respectively. Nevertheless, the energy deviations of both methods remain below 0.32 mHa throughout the 25 macro-cycles. At larger internuclear distances, particularly at $2.1$ \AA, more pronounced deviations are observed. 
This behavior may be associated with the increasing importance of static electron correlation upon bond stretching, where 
a larger number of electronic configurations may contribute 
significantly to the ground-state wavefunction. Nevertheless, 
the mean SC-SQD energy deviations remain below $1$~mHa for all the investigated geometries.
\\
To further examine the influence of subspace construction 
on the accuracy of SC-SQD, calculations at an internuclear 
distance of $1.1$ \AA{} are performed using 300, 500, and 600 
samples per batch while maintaining the same orbital-optimization 
step size ($\eta = 0.05$). Increasing the number of samples 
per batch substantially reduces both the magnitude and 
fluctuations of the energy deviation from CASCI, without 
significantly changing the overall energy evolution. With 
300 samples per batch, deviations of up to approximately 
$0.35$~mHa are observed, whereas increasing this parameter 
to 500 and 600 reduces the maximum deviation to approximately 
$2.2\times10^{-3}$ and $2.3\times10^{-3}$~mHa, respectively. 
These results demonstrate that the accuracy of the electronic 
ground-state reconstruction can be substantially improved 
through the sampling parameters without modifying the 
orbital-optimization step size.
\\
An important outcome of this comparison is the identification of computational conditions under which SC-SQD reproduces the ground-state energies obtained from established classical electronic structure methods. At an internuclear distance of $1.1$ \AA, increasing the number of samples per batch from 300 to 500 reduces the maximum energy deviation from CASCI by more than two orders of magnitude. A further increase to 600 samples per batch does not result in a noticeable improvement in accuracy, suggesting that 500 samples per batch are sufficient to achieve close agreement with both CASCI and DMRG under the investigated computational conditions. Importantly, this agreement is maintained throughout the self-consistent procedure rather than being limited to the final optimized orbital representation.
\\
The comparison with CASCI and DMRG provides a basis for selecting the number of samples per batch according to the desired energy accuracy. Increasing this parameter reduces the energy deviation from the CASCI
reference. When this deviation becomes negligible compared with the energy reduction achieved through orbital optimization, the effect of orbital optimization can be investigated with minimal influence from subspace truncation errors.
\\
The combined analysis reveals two complementary aspects of the SC-SQD framework. Orbital optimization governs the overall evolution of the total energy, whereas the 
construction of the determinant subspace determines the 
accuracy with which the ground-state energy is reconstructed in the corresponding orbital basis. This distinction allows the accuracy of the electronic structure calculation and the convergence of the orbital-optimization procedure to be assessed separately. Furthermore, identifying the sampling 
requirements for different molecular geometries provides 
insight into the computational conditions necessary to 
achieve a prescribed level of accuracy. The agreement with classical reference methods throughout successive macro-cycles supports the ability of SC-SQD to maintain an accurate description of the correlated electronic state during orbital optimization.
\subsection{Characterization of the optimized electronic structure}

\begin{figure}
    \centering
    \includegraphics[width=1\linewidth]{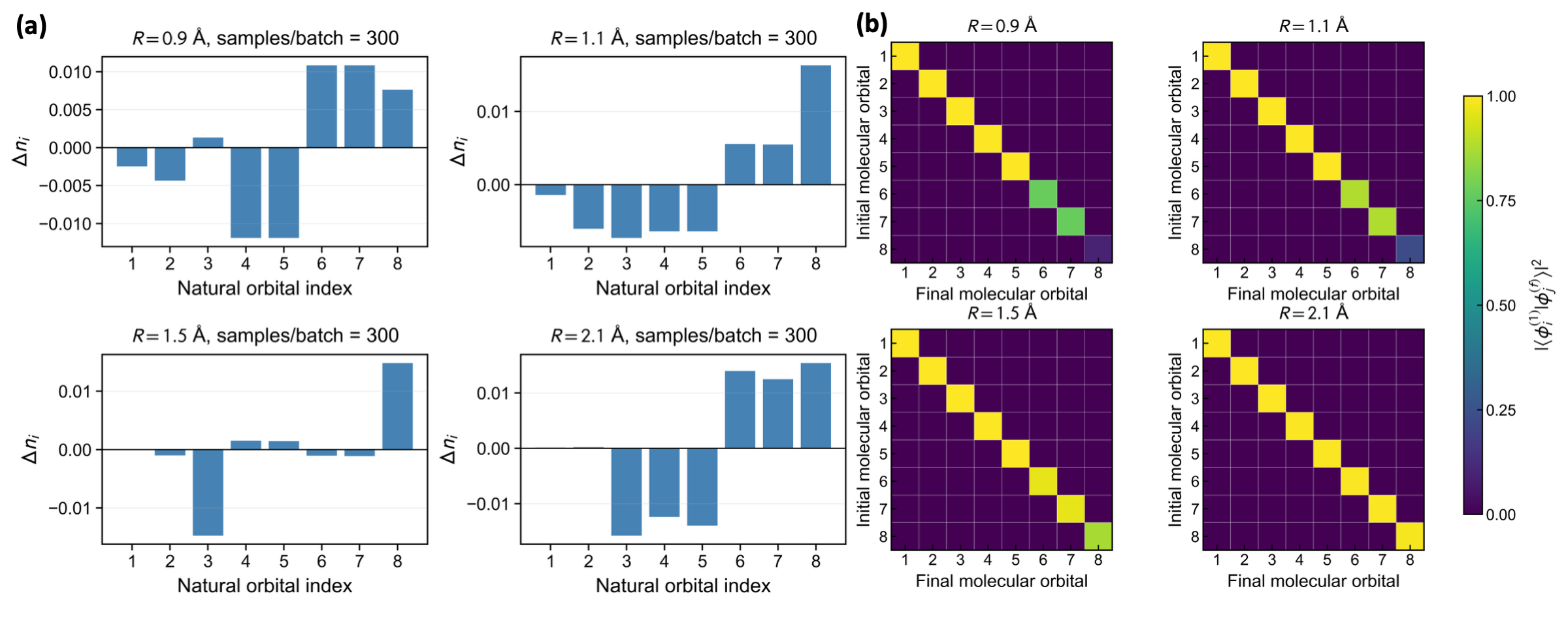}
    \caption{Characterization of the electronic structure following self-consistent optimization. (a) Changes in the natural orbital occupation numbers between the initial and final macro-cycles, $\Delta n_i=n_i^{(f)}-n_i^{(1)}$. Positive and negative values indicate an increase and decrease in the occupation numbers, respectively. (b) Squared overlap matrices between the initial and final active molecular orbitals, illustrating the changes in the orbital representation during SC-SQD. The color scale ranges from zero (no overlap) to unity (complete overlap). Both analyses are performed for N$_2$ at internuclear distances of 0.9, 1.1, 1.5, 
    and 2.1~\AA{}
    using AS(10e,8o) and 300 samples per batch.}
    \label{Fig 5}
\end{figure}

To further characterize the electronic structure obtained through SC-SQD, we analyze the changes in the natural orbital occupation numbers, obtained as the eigenvalues of the one-particle reduced
density matrix \cite{Lowdin1955}. While the preceding analysis establishes the energetic accuracy of the reconstructed electronic states, the present analysis provides a complementary perspective on how the electronic structure evolves during the optimization procedure.
\\
Figure \ref{Fig 5}(a) presents the differences between the natural orbital occupation numbers obtained from the initial and final macro-cycles for four internuclear distances. Although the magnitude of the occupation changes remains relatively small, on the order of $10^{-2}$, a redistribution of electronic occupations is observed. In particular, the occupation of the initially less occupied natural orbitals generally increases, accompanied by a reduction in the occupation of more highly occupied orbitals. The distribution of these changes varies with the internuclear distance, reflecting the geometry-dependent response of the electronic state to orbital optimization. The relatively small magnitude of these variations indicates that the self-consistent procedure modifies the electronic occupation distribution without substantially altering its overall characteristics. Natural orbital occupation numbers are invariant under a simple unitary change in representation of the same electronic state. Therefore, changes in these numbers indicate changes in the reconstructed electronic state.
\\
To further investigate the extent of orbital relaxation, Fig. \ref{Fig 5}(b) presents the squared overlap matrices between the initial and final active molecular orbitals. The squared overlap matrices provide further insight into
the orbital modifications induced by SC-SQD. The first five molecular orbitals largely preserve their initial character at all investigated internuclear distances,
whereas the remaining orbitals exhibit more pronounced changes, particularly at shorter internuclear distances.
The reduction in diagonal overlaps, accompanied by negligible off-diagonal contributions, suggests mixing with molecular orbitals outside the initial active space. These results provide direct evidence of changes in the active orbital basis during the self-consistent procedure. At an internuclear distance of 2.1~\AA{}, the high overlaps between the initial and final molecular orbitals indicate relatively small modifications
of the orbital basis. However, the persistent energy deviations from CASCI suggest that further improvement in the ground-state energy may require a more accurate representation of the correlated electronic state within the active space, rather than further modification of the molecular orbitals.
\\
The results demonstrate that considerable energy improvements can be achieved despite relatively small redistributions of electronic occupations and geometry dependent modifications of the active
orbital basis. These results emphasize the importance of optimizing the orbital representation in addition to reconstructing the correlated electronic state. 
\section{Conclusions}
In this work, we developed a self-consistent sample-based quantum diagonalization (SC-SQD) approach that integrates quantum sampling, classical subspace diagonalization, and molecular orbital optimization within an iterative framework. Leveraging the conventional SQD framework, which reconstructs the electronic state within a fixed
molecular orbital basis, SC-SQD allows both the correlated electronic state and its underlying orbital representation to evolve self-consistently.
\\
The performance of the proposed approach was investigated for the N$_2$ molecule at different internuclear distances using quantum hardware. The results demonstrate that self-consistent optimization substantially reduces ground-state energy. Benchmarking against CASCI and DMRG demonstrates the energetic accuracy of the reconstructed electronic states within the corresponding molecular orbital bases. Increasing the number of samples per batch further reduces deviations from the classical reference energies. 
The analysis of natural orbital occupation numbers and molecular orbital overlaps reveals a geometry-dependent redistribution of electronic occupations and modification of the active orbital basis. The results demonstrate that substantial energetic improvements can be achieved even with
relatively small changes in the electronic occupations and orbital character. These findings highlight the energetic significance of orbital relaxation coupled with the iterative reconstruction of the correlated electronic state within the updated molecular orbital basis.
\\
Recent methodological developments based on SQD \cite{Shajan2025,Danilov2025,Wang2026,Fortin2026} demonstrate its flexibility in addressing different challenges in quantum chemistry. The proposed SC-SQD framework demonstrates the flexibility and potential of SQD as a foundation for further methodological developments in quantum chemistry. In particular, it opens new possibilities for obtaining optimized correlated electronic wavefunctions on current quantum hardware, a task that remains challenging for conventional quantum algorithms due to hardware limitations.
\\
The present study establishes a foundation for extending SC-SQD to more challenging molecular systems, particularly those characterized by strong electron correlation, complex electronic configurations, and large active spaces. 
Future investigations will focus on further
methodological developments of SC-SQD to improve its computational efficiency, convergence behavior, and applicability to larger and more complex molecular systems. Of particular interest is the extension of the proposed framework to transition-metal
complexes, molecular dissociation, and chemical reaction pathways, where an accurate description of electron correlation and orbital relaxation is essential.



\section*{Acknowledgments}

The author gratefully acknowledges the Quantum Business Frontier Division (QBFD) and Prof. Kion Kim at Yonsei University for providing the research environment and computational resources necessary to conduct this work.

\end{document}